\documentclass{ieeeaccess}
\usepackage{cite}
\usepackage{amsmath,amssymb,amsfonts}
\usepackage{graphicx}
\usepackage{textcomp}
\usepackage{booktabs}
\usepackage{xcolor}
\usepackage{algorithm}
\usepackage{algorithmic}
\graphicspath{{figs/}}

\makeatletter
\def\EOD{\global\eoddefinedtrue}   % keep the class-required \EOD but suppress its end-of-document bullet
\makeatother

\begin{document}
\history{Preprint --- December 2026. This manuscript has not yet been peer-reviewed.}

\title{Liquid-Metal Reconfigurable Intelligent Surfaces With Per-Element 2-D Beam Steering: A Full-Wave-Informed 3GPP System-Level Evaluation}
\author{\uppercase{Spyros Lavdas}\authorrefmark{1,2},
\uppercase{George A. Ropokis}\authorrefmark{1,2},
\uppercase{and Constantinos B. Papadias}\authorrefmark{1,2}}
\address[1]{Department of Computing and Mathematics, Deree -- The American College of Greece, Athens, Greece (e-mail: slavdas@acg.edu)}
\address[2]{SWiFT Lab, The American College of Greece, Research Center, Athens 15342, Greece}
\tfootnote{The MULTIPLY-6G project has received funding from the Smart Networks and Services Joint Undertaking (SNS JU) under the European Union's Horizon Europe research and innovation programme under Grant Agreement No 101293106. Views and opinions expressed are however those of the author(s) only and do not necessarily reflect those of the European Union or the SNS JU. Neither the European Union nor the granting authority can be held responsible for them.}

\markboth
{Lavdas \headeretal: Liquid-Metal RIS for Coverage Holes: A 3GPP System-Level Evaluation}
{Lavdas \headeretal: Liquid-Metal RIS for Coverage Holes: A 3GPP System-Level Evaluation}

\corresp{Corresponding author: Spyros Lavdas (e-mail: slavdas@acg.edu).}

\begin{abstract}

Liquid-metal antenna arrays are an emerging technology: the surface reshapes
itself by moving a conductive fluid and holds each configuration with no bias
power. This work rests on two firsts. To our knowledge, it is the first time a
fully passive liquid-metal antenna array of this scale is designed and
characterised by full-wave electromagnetic fields as a reconfigurable intelligent
surface (RIS); and it is the first time such a surface is taken inside a 3GPP
network evaluation, to restore a usable path to users in coverage holes, where no
base station is in line of sight. In a system-level
simulation of urban-macro and urban-micro deployments, the simulator is driven by
the full-wave far fields of the complete 32-by-32 panel, computed at the real
three-dimensional incidence of the deployment, together with a CST-calibrated
surrogate model for the denser beam-steering grid; obtained for the whole surface,
these fields carry the mutual coupling between elements and the finite-array
effects that idealised element models omit. The surface is steered element by
element in two dimensions. The fields follow the generalised law of reflection to
within a median of 0.3 degrees, and a calibrated model reproduces the network
results to within about one percent. Steering in elevation as well as azimuth is
decisive: azimuth-only control recovers less than half of the two-dimensional
gain, whereas eight liquid states per element reach 98 percent of an ideal
continuous-phase surface in absolute throughput and recover about 88 percent of
the throughput a RIS adds over no RIS. For the shadowed users, the mean throughput rises by
about 15 percent in urban-macro and 20 percent in urban-micro, and more than a
third gain over ten percent. Because the liquid holds its state with no holding power and
the surfaces rarely re-steer, the gains are delivered at a small fraction of the
RIS-layer power of diode- or varactor-tuned surfaces.

\end{abstract}


\titlepgskip=-21pt

\maketitle

%==================================================================================================
\section{Introduction}
\label{sec:introduction}
\PARstart{T}{he} upper mid-band (FR3, about 7 to 24\,GHz) is important for 5G-Advanced and 6G. It gives wide bandwidth, and its signals travel better than millimetre-wave signals. But at higher frequencies, coverage is harder. Buildings and streets create shadowed spots where a user has no line-of-sight (LOS) path to any base station (BS), and the reflected and diffracted paths that are left are weak. These spots are coverage holes, and they are where extra capacity is most needed and hardest to provide.

A reconfigurable intelligent surface (RIS) fits this problem well. It is a passive panel. When it has an LOS path to both a base station and a shadowed user, it can send a controlled beam into the hole. This gives a second path where the direct path has failed, and it needs no new site and no active radio. For this reason, RIS have been proposed to remove coverage dead zones and shadowed areas~\cite{encinas2023,farre2024}.

There are two gaps between how an RIS is tested at system level and how it works as hardware. The first is the element model. System-level studies that use a 3GPP channel model usually model each element in a simple way: a fixed gain and a phase shift that does not depend on angle~\cite{yuan2024,gu2022}. Where the full-wave fields of a real surface have been used, they were placed in ray tracing or in a non-3GPP simulator~\cite{hao2024}. A real surface is not angle-independent and not lossless. Its beam loses gain and shifts in angle as the incidence angle changes. A strong specular part leaks even when the surface points somewhere else. Its phase can take only a few values. And the elements affect each other through mutual coupling. Simple per-element and array-factor models drop this mutual coupling and the finite-array edge effects. Whether these effects still matter at the network level, or are averaged out, has not been tested inside a 3GPP system-level simulation.

The second gap is how the surface is switched. Most surfaces switch their elements with PIN diodes or varactors. These need a bias voltage to hold a state, so the power grows with the number of control points~\cite{wang2022,pei2021}. A newer idea is to reconfigure by moving or reshaping a material: fluid reconfigurable intelligent surfaces, liquid metasurfaces, and liquid-crystal surfaces~\cite{Shen20254192,Xiao202610791,Guirado20245626}. But these works study the hardware or use simple element models in the analysis; none puts the full-wave fields of the surface into a 3GPP system-level simulation. Liquid metal changes the physical shape of the element. Once the fluid is in place, it holds each state with no bias power. The cost is slower, mechanical switching. So it trades holding power for switching speed, and it raises a new question: how fast must the surface switch? A system-level study can answer this; a study that ignores the element cannot.

This paper looks only at the users an RIS can really help: users that are non-LOS (NLOS) to every base station, inside the coverage holes above. A user with a strong direct link gains nothing from a second, longer path. We treat this as the starting point of the study, not as a result, and we report network-wide numbers only as background.

Within this scope, we test a liquid-metal RIS inside a 3GPP TR~38.901~\cite{TR38901} system-level simulation of urban-macro (UMa) and urban-micro (UMi) networks. Every RIS link is built from the full-wave far field of a $32\times32$ surface, with a CST-calibrated surrogate model standing in for the dense steering grid. We compute this field in CST at the real three-dimensional incidence of the deployment, so the mutual coupling between elements and the finite-array behaviour are part of the model and not idealised away. The surface is steered element by element in two directions: in azimuth and, importantly, in elevation. To our knowledge, this is the first work to take a liquid-metal RIS from a full-wave design, with mutual coupling fully included, all the way to a 3GPP system-level result.

The contributions of this paper are:
\begin{enumerate}
\item \emph{A passive liquid-metal antenna array, from full-wave design to a 3GPP network.} To our knowledge, the first fully passive liquid-metal antenna array of this scale to be designed and characterised by full-wave electromagnetic fields as an RIS, and the first to be tested at system level under TR~38.901 UMa and UMi, with every RIS link driven by the full-wave far field of the $32\times32$ surface at the real three-dimensional incidence of the deployment. We check the chain in two ways: the fields against the generalised law of reflection, and the RIS model against the fields inside the network (Section~\ref{sec:res_fields}).
\item \emph{Moving the liquid is what creates the gain.} On the same surface, at the same place and for the same users, we compare the liquid at rest, the liquid moved per column, and the liquid moved per element. Eight liquid positions per element reach 98\,\% of an ideal continuous-phase RIS (Section~\ref{sec:res_liquid}).
\item \emph{How fast the liquid must move.} We study the trade-off between the liquid-metal switching time and the user-attachment policy, and turn it into a target for how fast the liquid must move (Section~\ref{sec:res_tsw}).
\item \emph{Holding the beam at zero power.} We compare the energy use of the liquid-metal RIS with PIN-diode and varactor RIS, using the switching rate measured in the network (Section~\ref{sec:res_energy}).
\end{enumerate}

%==================================================================================================
\section{Related Work}
\label{sec:related}
Many studies test an RIS at system level. Most of them use a 3GPP channel model together with a simple element: a fixed gain and a phase shift that does not change with angle~\cite{yuan2024,gu2022,dorokhin2022}. This keeps the simulation light, but it hides the real behaviour of the surface. Some works do use the full-wave fields of the surface, but they place these fields in ray tracing or in a non-3GPP simulator~\cite{hao2024}. For coverage problems, the RIS is often modelled with a flat gain to fill dead zones or shadowed areas~\cite{encinas2023,farre2024,Vaquero2022794}. None of these works puts the full-wave fields of the surface, with mutual coupling, inside a 3GPP system-level simulation. System-level simulation is the standard way to measure such network-wide effects, for example in adaptive and machine-learning beamforming for 5G mmWave MIMO~\cite{Lavdas2021hybrid,Lavdas2022mlbeam}.

On the hardware side, most surfaces switch each element with a PIN diode or a varactor. These parts need a bias voltage to hold a state, so the power grows with the number of elements~\cite{wang2022,pei2021}. To describe the real response more closely, extended equivalent-circuit models of the element have been proposed~\cite{Costa20241215}. A newer line of work reconfigures the surface by moving or reshaping a material. This includes fluid reconfigurable intelligent surfaces and liquid metasurfaces~\cite{Shen20254192,Xiao202610791,Salem202614426}, and liquid-crystal surfaces~\cite{Guirado20245626}. Liquid metal is close to this idea: it changes the shape of the element and holds each state with no bias power~\cite{sharbati2024}. All of these works study the hardware or use simple element models in the analysis; they do not drive a 3GPP system-level simulation with full-wave fields.

Liquid-metal and fluid antennas are an active research area on their own. Liquid metal and other fluids have been used to tune single antennas, where moving or reshaping the conductor changes the frequency, the pattern, or the polarisation~\cite{Song20194907,Shah20242027}. The same idea has been taken to the surface level as a fluid reconfigurable intelligent surface, in which each element can change its pattern or switch on and off~\cite{Xiao20251143,Xiao20253124}. Most of these surface studies, however, test the idea with analytical or circuit-level element models and report link- or cell-level performance. They do not use the full-wave fields of the whole surface, and they do not run inside a 3GPP system-level simulation. Our surface uses the same liquid-metal principle, but it is described by full-wave fields and tested in a 3GPP network.

RIS hardware can also steer the beam, and recent surfaces scan over wide angles in two dimensions~\cite{Oh2023,Xia2025_2,Zhang20242900}. In a real deployment, however, the wave reaches the surface at an oblique, three-dimensional angle, and the beam must move in elevation as well as in azimuth. These hardware works show that the surface can steer, but they do not test it in a network, and system-level studies usually assume a wave that arrives straight on and a simple element. Our study keeps the real three-dimensional incidence and steers the surface per element in both directions inside the network.

Our work joins these two lines. We take a liquid-metal RIS, compute its full-wave fields for the whole $32\times32$ surface so that mutual coupling and finite-array effects are included, steer it per element in two directions, and run it inside a 3GPP system-level simulation of coverage holes. To our knowledge, this combination has not been done before.

\section{Liquid-Metal RIS}
\label{sec:lmris}

Fig.~\ref{fig:geometry} shows the unit cell. It is a metal patch on a grounded Rogers RO4350B substrate (dielectric constant 3.48, loss tangent 0.0037, thickness 1.524\,mm, 35\,$\mu$m copper). A short microstrip stub leaves the patch, and the stub is cut by seven small gaps. Each gap can be filled with liquid metal (EGaIn) or left empty. We fill the gaps one by one, starting from the patch and moving outwards. The number of filled gaps is the state, written NON, and it runs from~0 (all empty) to~7 (all filled), so the cell has eight states. Filling more gaps makes the stub electrically longer, which changes the phase of the reflected wave. Fig.~\ref{fig:geometry}(b) shows three states, and Fig.~\ref{fig:geometry}(c) a cross-section through the stub. This liquid-metal cell builds on our earlier EGaIn liquid-antenna designs, where selective microfluidic filling tuned the beam direction and the frequency of small arrays~\cite{Lavdas2025isvlsi,Lavdas2025egain}.

How the liquid metal is pushed into a gap and pulled back out sets how fast the cell can change state. The metal can be moved by a small pump or syringe~\cite{Kelley2013}, by pneumatic pressure~\cite{Song2026pneu}, or by a voltage that drives the metal into a channel and withdraws it again through an electrochemical change of its surface tension~\cite{Khan2015recap}. These actuators act in tens of milliseconds to seconds, far slower than a diode but fast enough for a surface that rarely re-steers. Because the actuator sets the switching time, we do not fix a single value but study how it affects the network in Section~\ref{sec:res_tsw}.

\Figure[](topskip=0pt, botskip=0pt, midskip=0pt)[width=\textwidth]{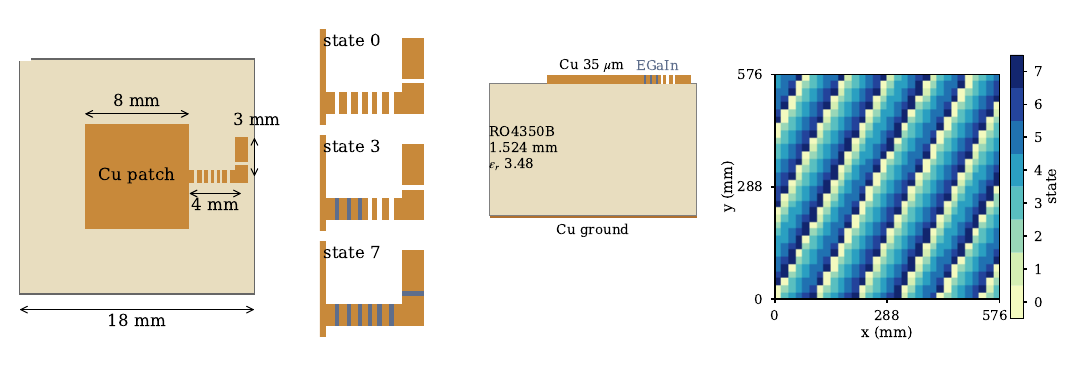}
{\textbf{Liquid-metal RIS.} (a) Unit cell, top view (state 0). (b) The EGaIn fills the first $N$ gaps of the stub (states 0, 3, 7). (c) Cross-section along the stub (state 3, vertical scale exaggerated). (d) $32\times32$ surface: liquid-metal state of every element for a beam steered to (20\textdegree, $-$10\textdegree).\label{fig:geometry}}

\Figure[](topskip=0pt, botskip=0pt, midskip=0pt)[width=\textwidth]{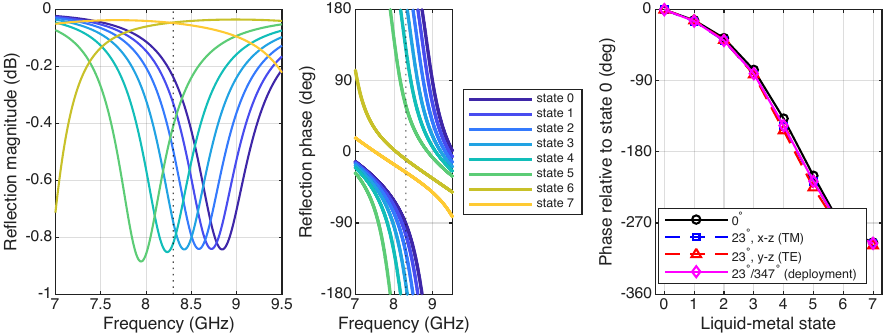}
{\textbf{Unit cell, CST Floquet analysis, x-polarisation.} (a) Reflection magnitude and (b) phase of the eight states at normal incidence. (c) Phase of each state relative to state 0 at 8.3\,GHz, at normal incidence and at 23\textdegree{} incidence (x-z plane, y-z plane, deployment angle).\label{fig:unitcell}}
We find the reflection of each state in CST with a Floquet (infinite-array) model, so the mutual coupling between neighbouring cells is already included. Fig.~\ref{fig:unitcell} shows the result at 8.3\,GHz for a wave polarised along the stub. The eight states keep almost the same reflection magnitude---they differ by less than about 0.8\,dB---while their phase moves across a range in eight steps, the largest step being about 72\textdegree. For the orthogonal polarisation the cell behaves as a plain mirror: the reflection is almost the same for every state (within about 0.2\,dB) and the cross-polar level stays below $-24$\,dB. The eight phases are well spread only over a narrow band, about 8.2 to 8.5\,GHz, so the cell is narrowband; we design and work at 8.3\,GHz.

In the deployment the wave does not hit the surface head-on. Fig.~\ref{fig:unitcell}(c) compares the state phases at normal incidence and at the real incidence angle of about 23\textdegree. The phases move only a little---about 9\textdegree{} at most and about 5\textdegree{} on average---and the magnitude changes by less than 1\,dB, so the state library is stable with the incidence angle. We use this result in Section~\ref{sec:fullwave}.

We build the surface from $32\times32$ of these cells on a square grid with 18\,mm spacing, which is 0.498 of a wavelength at 8.3\,GHz. This spacing is below half a wavelength, so the surface has no grating lobes at any steering angle. To point the beam at a chosen direction in azimuth and elevation, we give each cell the state whose phase is closest to the phase that this cell needs, taken from the library. This gives a two-dimensional state map, one state per cell. Fig.~\ref{fig:geometry}(d) shows an example map for a beam steered to (20\textdegree, $-10$\textdegree). We prepare these maps on a grid of target directions; the main results use a 2.5\textdegree{} grid.

The reflection library and the surface fields are both computed with the full-wave solver CST Studio Suite (CST Microwave Studio)~\cite{cst}. For the unit cell we use the frequency-domain solver with a tetrahedral mesh, a Floquet port with two modes above the cell and a perfect conductor below, and we refine the mesh until the reflection changes by less than about 0.01 between passes. For the full $32\times32$ surface we use the time-domain solver with a plane-wave source and open (absorbing) boundaries on all sides, and we record the far field from 7.5 to 9.0\,GHz.

\section{Full-Wave Characterisation}
\label{sec:fullwave}

We first check the full-wave fields at normal incidence. Fig.~\ref{fig:validation}(a) compares the beam peak from CST with the peak from the calibrated model that we use to build the dense library. The two agree closely: the median difference is 0.00\,dB and the largest is 0.90\,dB over the tested cases. So the calibrated model follows the full-wave fields at the beam.

In the deployment the wave arrives at an oblique, three-dimensional angle. We compute the full-wave fields at this incidence (about 23\textdegree) for 104 steering states and check where the beam points. Fig.~\ref{fig:validation}(b) shows that the beam follows the generalised law of reflection: the pointing error has a median of 0.32\textdegree{} and a maximum of 0.92\textdegree{} over all 104 states. The surface therefore steers where expected, even away from normal.

A real surface does not keep all of its energy in the steered beam. Fig.~\ref{fig:validation}(c) shows the peak of the steered beam and of the specular (mirror) leakage against the beam angle. The beam loses gain as it moves away from the specular direction---about 0.3\,dB at 20\textdegree{} and about 1.2\,dB at 40\textdegree---and the practical steering limit is about 55\textdegree, which is not symmetric about the specular direction. The specular part stays strong: on average the beam is only about 6.9\,dB above the specular leakage. A simple array-factor model misses the far side lobes by up to about 6\,dB, while it matches the main beam and the specular lobe within a fraction of a decibel; the full-wave fields keep these lobes correct.

When the liquid is at rest (state $(0,0)$, every cell the same) the surface is a plain mirror. Its specular peak at 23\textdegree{} incidence is 28.9\,dBsm, close to the 29.6\,dBsm of a flat metal plate of the same size computed by physical optics (Fig.~\ref{fig:col2d}(b)). This is the ``why not a metal plate?'' baseline: the plain mirror already sends a strong beam in the specular direction, and the gain of the RIS comes from moving the liquid to steer away from it.

Fig.~\ref{fig:col2d}(a) shows why the steering must be two-dimensional. If every column shares one state (column control), the beam can move in azimuth but its elevation is fixed: the $-3$\,dB elevation span of all column states covers only a narrow strip. Per-element control adds the second direction. The $32\times32$ elevation beam is only about 3\textdegree{} wide, so without elevation steering the surface misses users above or below the specular plane. We measure the size of this effect at system level in Section~\ref{sec:res_liquid}.

Although the far-field distance of the surface is large, an element-by-element near-field sum differs from the far field by at most about 0.3 to 0.4\,dB at the nearest hole user (10\,m), so the far-field library is valid here.

\Figure[t!](topskip=0pt, botskip=0pt, midskip=0pt)[width=\textwidth]{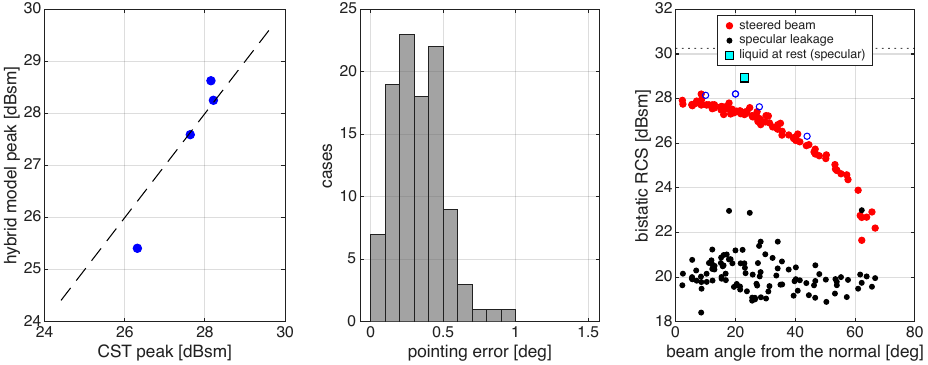}
{\textbf{Full-wave validation of the $32\times32$ surface.} (a) Beam peak, CST-calibrated model vs CST, normal incidence. (b) Pointing error of the 104 steered beams vs the generalised law of reflection, 23/13\textdegree{} incidence. (c) Peak bistatic RCS of the steered beam and of the specular leakage vs beam angle; dotted line: PO metal plate of the same size.\label{fig:validation}}

\Figure[t!](topskip=0pt, botskip=0pt, midskip=0pt)[width=\textwidth]{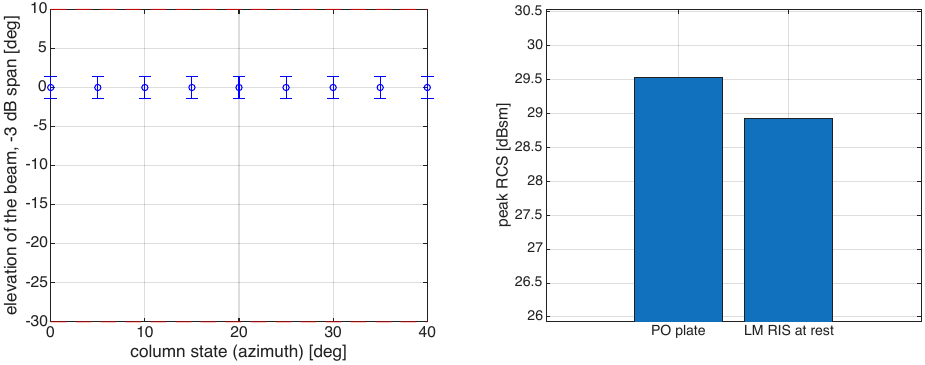}
{\textbf{Column vs per-element control.} (a) Elevation of the beam ($-3$\,dB span) for every column state: column control cannot steer in elevation. (b) Specular peak at 23\textdegree{} incidence: PO metal plate vs the liquid-metal RIS at rest.\label{fig:col2d}}

\section{From Full-Wave Fields to the System-Level Simulator}
\label{sec:fields2sls}
The system-level simulator needs the reflection of the surface for every base-station--RIS--user path. We take this straight from the full-wave far fields. For a given steering state, CST gives the far field of the whole surface in every direction, at the deployment incidence; for each link, we read this field in the direction from the RIS to the user. We keep the fields in the physical frame of the panel and use them as they are. The incidence angle and the scan loss are already inside the fields, so we add no extra factor.

Concretely, each RIS is treated as a bistatic scatterer whose far field is the quantity characterised in Section~\ref{sec:fullwave}. Its gain is obtained from the full-wave co-polar bistatic radar cross-section $\sigma_r(s)$ towards the user as $G^\mathrm{RIS}_r(s)=4\pi\,\sigma_r(s)/\lambda^2$, which follows from equating the two-hop far-field model with the bistatic radar equation~\cite{hao2024}. The cascaded coupling loss of the base-station--RIS--user link in liquid state $s$ is then
\begin{equation}
\mathrm{CL}^\mathrm{RIS}_r(s)=L_1(r)+L_2(r)-G_\mathrm{BS}(r)-10\log_{10}\!\frac{4\pi\,\sigma_r(s)}{\lambda^2},
\label{eq:cascade}
\end{equation}
where $L_1$ and $L_2$ are the path losses of the base-station--RIS and RIS--user hops from the TR~38.901 line-of-sight model with log-normal shadowing, $G_\mathrm{BS}$ is the base-station beam gain towards the RIS, the user antenna is isotropic, and $\sigma_r(s)$ is the quantity of Fig.~\ref{fig:validation}(c), for example 28.9\,dBsm with the liquid at rest. For a user inside the Fraunhofer distance the two-hop term is replaced by the ETSI near-field model~\cite{etsi_ris003}. The direct link uses the same TR~38.901 path loss without the RIS term, and the coupling loss reported in Section~\ref{sec:res_fields} is the smaller of the two. The per-stream gains in~\eqref{eq:rank2} are $g=10^{-\mathrm{CL}/10}$.

A sector has two RIS, and the two see the base station from opposite sides. The unit cell is not symmetric, because the stub bends, so the second RIS cannot reuse the first one's fields by a rotation. Instead we mirror the copper layout. Maxwell's equations are symmetric under a mirror, so the mirrored cell has the mirrored fields, and no extra CST run is needed.

The full-wave fields are computed on a 5\textdegree{} grid of steering directions (104 states at the deployment incidence). The main results use a finer 2.5\textdegree{} grid, which would need far more CST runs than is practical. For the dense grid we use a model instead: an array factor built from the simulated state library and calibrated to the CST fields (beam gain, specular level, and cross-polar level). We check this model against the raw fields on the common 5\textdegree{} grid, and at system level the two give the same throughput of the hole users to within about 1\,\% (Section~\ref{sec:res_fields}). The calibrated library therefore stands in for the full-wave fields on the dense grid, while the raw fields are kept as the ground truth.

We also build an ideal RIS of the same size and the same 2.5\textdegree{} grid, with continuous phase, no loss and no leakage, and a 3-bit version of it. This is the upper bound that an idealised element model would predict, and we use it to show how close the real liquid-metal surface comes to it (Section~\ref{sec:res_fields}).

\section{System Model}
\label{sec:system}

\begin{figure}[t!]
\centering
\includegraphics[width=\columnwidth]{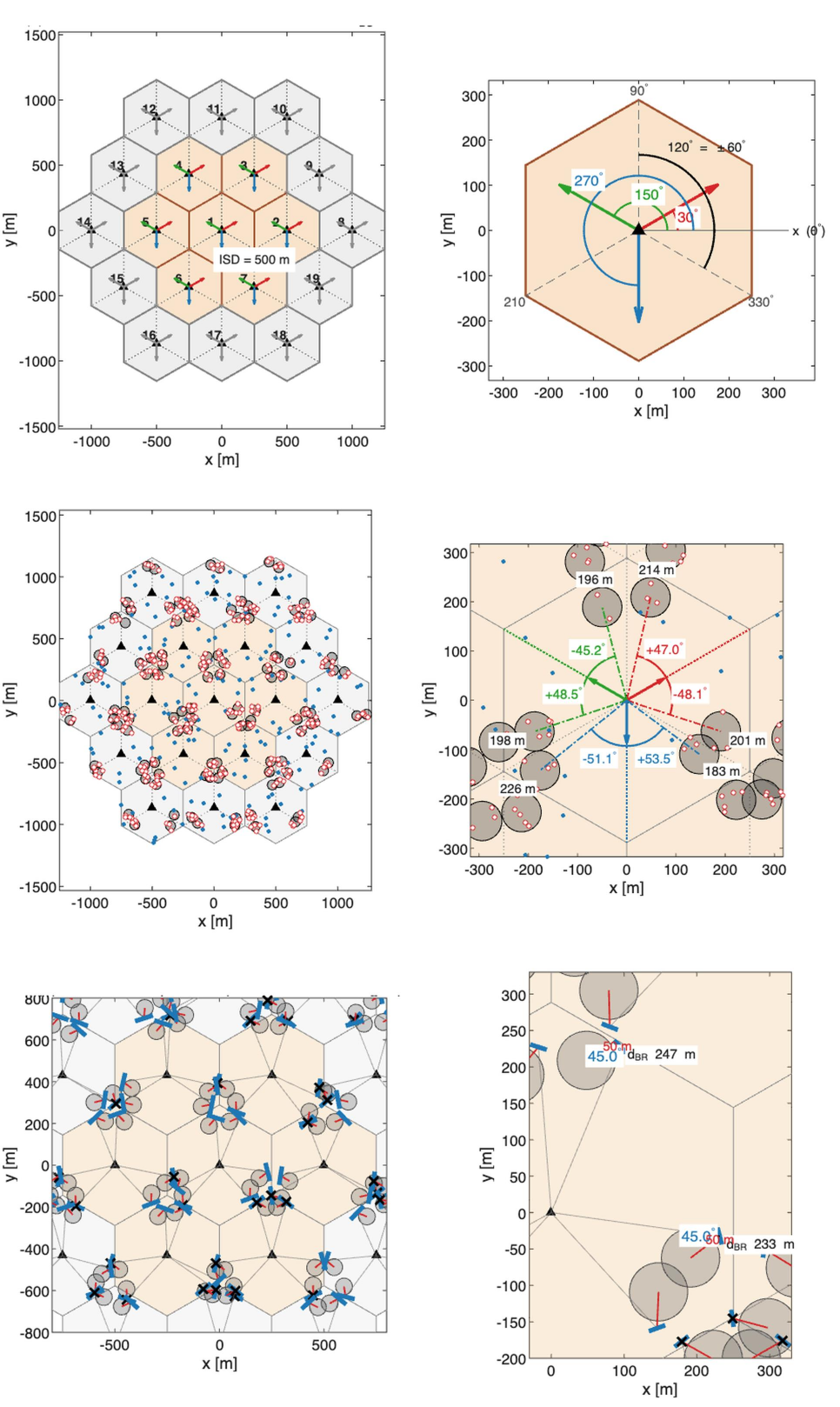}
\caption{\textbf{Network deployment.} (top) Hexagonal layout of 19 three-sector sites, ISD 500\,m, $h_\mathrm{BS}=25$\,m, with the boresights and sector borders of the central site. (middle) Users and coverage holes over all sites, with the hole offsets and distances of the central site. (bottom) RIS deployment: one RIS per hole (114 in total), each turned 45\textdegree{} so that its plain mirror reflection points at the hole centre.}
\label{fig:network}
\end{figure}

We run the study in the 3GPP urban-macro (UMa) and urban-micro (UMi) scenarios of TR~38.901~\cite{TR38901}, with the standard layout of 19 sites and three sectors per site (Fig.~\ref{fig:network}), and we collect statistics from the seven inner sites. Each base station uses an $8\times16\times2$ panel with digital beams taken from a fixed codebook of 150 beams, one beam per polarisation per physical resource block (PRB). The transmit power, the noise figure and the other radio parameters follow TR~38.901. The carrier is at 8.3\,GHz with a 20\,MHz bandwidth. The main simulation parameters are collected in Table~\ref{tab:params}.

\begin{table}[t]
\caption{Main simulation parameters (3GPP TR~38.901~\cite{TR38901}).}
\label{tab:params}
\centering
\footnotesize\setlength{\tabcolsep}{4pt}
\begin{tabular}{@{}lll@{}}
\toprule
Parameter & UMa & UMi \\
\midrule
\multicolumn{3}{@{}l}{\textit{Network}}\\
Inter-site distance & 500\,m & 200\,m \\
BS height $h_\mathrm{BS}$ & 25\,m & 10\,m \\
Min. BS--UE distance & 35\,m & 10\,m \\
BS transmit power & 49\,dBm & 44\,dBm \\
Topology & \multicolumn{2}{c}{19 sites, 3 sectors; 7 inner evaluated} \\
Carrier / bandwidth & \multicolumn{2}{c}{8.3\,GHz / 20\,MHz (106 PRB, 15\,kHz)} \\
UE noise figure / XPR & \multicolumn{2}{c}{9\,dB / 9\,dB} \\
UE speed / interferers & \multicolumn{2}{c}{3\,km/h / 4 full-channel sectors} \\
\midrule
\multicolumn{3}{@{}l}{\textit{BS panel (Table 7.8-2A, Config 3)}}\\
Array $M\!\times\!N\!\times\!P$ & \multicolumn{2}{c}{$8\times16\times2$, $0.5\lambda$ spacing} \\
Codebook & \multicolumn{2}{c}{150 DFT beams ($O=2$), $|\phi|\le60^\circ$} \\
\midrule
\multicolumn{3}{@{}l}{\textit{Users and coverage holes}}\\
Users per sector & \multicolumn{2}{c}{10 ($2/3$ in holes), $h_\mathrm{UT}=1.5$\,m} \\
Holes per sector & \multicolumn{2}{c}{2, NLOS from every site} \\
Hole radius & 40\,m & 20\,m \\
Hole distance & 180--260\,m & 70--95\,m \\
Hole offset & \multicolumn{2}{c}{$45$--$55^\circ$ from boresight} \\
\midrule
\multicolumn{3}{@{}l}{\textit{Liquid-metal RIS}}\\
Size / pitch & \multicolumn{2}{c}{$32\times32$ / 18\,mm ($0.498\lambda$)} \\
Height / turn & \multicolumn{2}{c}{6\,m / 45\textdegree} \\
RIS--hole distance & 50\,m & 30\,m \\
Incidence (normal, az.) & \multicolumn{2}{c}{$\sim23^\circ$, $13^\circ$} \\
Library & \multicolumn{2}{c}{2-D $2.5^\circ$ grid; 8 states/element} \\
\midrule
\multicolumn{3}{@{}l}{\textit{Control, attachment, scheduling}}\\
Switching time $T_\mathrm{sw}$ & \multicolumn{2}{c}{10\,ms (swept 10--1000\,ms)} \\
Hold time $T_\mathrm{hold}$ & \multicolumn{2}{c}{$\max(10\,\text{ms},\,5T_\mathrm{sw})$} \\
Attachment bound $\Delta$ & \multicolumn{2}{c}{3\,dB (bounded) / $\infty$ (unbounded)} \\
Scheduler & \multicolumn{2}{c}{proportional fair, $T_c=100$ slots} \\
\midrule
\multicolumn{3}{@{}l}{\textit{Simulation}}\\
Drops / time & \multicolumn{2}{c}{8 (headline), 2 (sweeps) / 2\,s} \\
Slot / CSI delay & \multicolumn{2}{c}{1\,ms / 5\,ms} \\
\bottomrule
\end{tabular}
\end{table}

A user can be served on the direct link, through a RIS, or on both at once. When it is served on both, we allow rank-2 transmission to the same user, carried by the two orthogonal polarisations of the user terminal: the first layer is the vertical (V) stream on the direct beam, and the second layer is the horizontal (H) stream through the RIS, which controls the co-polar reflection on that polarisation. The two streams are therefore separated at the receiver by polarisation, not by two co-polar paths, so the second path does not have to be resolvable in the spatial domain. They are not perfectly isolated: each leaks into the other port through the finite cross-polar ratio $\kappa$ (the XPR, 9\,dB). For a user served on both layers the per-stream signal-to-interference-and-noise ratios are therefore
\begin{equation}
\begin{aligned}
\gamma_\mathrm{V}&=\frac{(P/2)\,g^\mathrm{dir}}{N_0+I_\mathrm{V}+(P/2)\,g^\mathrm{RIS}/\kappa},\\[4pt]
\gamma_\mathrm{H}&=\frac{(P/2)\,g^\mathrm{RIS}}{N_0+I_\mathrm{H}+(P/2)\,g^\mathrm{dir}/\kappa},
\end{aligned}
\label{eq:rank2}
\end{equation}
where $g^\mathrm{dir}$ and $g^\mathrm{RIS}$ are the direct and the cascaded BS--RIS--user channel gains, $N_0$ is the noise, and $I_\mathrm{V},I_\mathrm{H}$ the inter-cell interference on the two ports. The per-PRB power $P$ is shared equally between the two streams ($P/2$ each), so a rank-2 user spends the same total power as a rank-1 user and the comparison between them is fair. Rank-2 thus pays off only when both the direct and the RIS path are strong relative to $\kappa$. A proportional-fair scheduler assigns the PRBs. The simulation runs in time with fast fading (Doppler) and a short channel-state delay of 5\,ms, and it counts as interference the beams of the other sectors and the reflections of the other RIS.

A coverage hole is a place where a user has no line-of-sight path to any site, so the direct link is weak from every direction. We place these holes as 40\,m spots in UMa and 20\,m spots in UMi at the cell edge, and call the users inside them the hole users. These are the users the study is about; we never claim a benefit for users with a good direct link.

Each sector has two RIS, placed at shadowed holes. A RIS is turned so that its plain mirror reflection points at the centre of its hole, which sets the surface at 45\textdegree{} to the line between the base station and the hole, at a distance of 50\,m from the hole in UMa (30\,m in UMi). With this geometry the wave reaches every RIS at almost the same angle in both scenarios: about 23\textdegree{} from the surface normal and 13\textdegree{} in azimuth. This is the single incidence used for the full-wave fields in Section~\ref{sec:fullwave}.

The surface is driven as set out in Algorithm~\ref{alg:ris}. Two decisions matter: which sector serves each user, and which liquid state each RIS holds. The attachment is decided once per user drop, from the large-scale link budgets. A user is served by the sector with the strongest direct link, unless a RIS offers a stronger cascaded path, in which case the user may be moved to the sector that feeds that RIS. We test two attachment policies. In the bounded policy, a user is moved to a RIS only when the direct link of that RIS's sector is at most 3\,dB weaker than the user's best direct link, which keeps the move local and safe. In the unbounded policy, a user is moved to the best RIS whenever its cascaded path beats the direct link, even across sector borders. The bounded policy is robust; the unbounded policy is more aggressive and depends on how fast the RIS can switch, which we study in Section~\ref{sec:res_tsw}.

\begin{algorithm}[t]
\caption{Liquid-metal RIS operation (per user drop)}
\label{alg:ris}
\begin{algorithmic}[1]
\REQUIRE direct gains $g_\mathrm{d}(k,j)$; cascaded RIS gains $g_\mathrm{c}(k,r,s)$; allowed states $\mathcal{A}_r$; bound $\Delta$ (3\,dB bounded, $\infty$ unbounded); $T_\mathrm{sw}$; $T_\mathrm{hold}=\max(10\,\text{ms},5T_\mathrm{sw})$; PF window $T_c$
\STATE \textit{// RIS-aware attachment (once per drop, large scale)}
\FORALL{users $k$}
  \STATE $j_0 \leftarrow \arg\max_j g_\mathrm{d}(k,j)$ \COMMENT{best direct sector}
  \STATE $g_\mathrm{R}(k,r)\leftarrow \max_{s\in\mathcal{A}_r} g_\mathrm{c}(k,r,s)$;\; $r^\star\leftarrow\arg\max_r g_\mathrm{R}$
  \IF{$g_\mathrm{R}(k,r^\star) > g_\mathrm{d}(k,j_0)$ \AND $g_\mathrm{d}(k,j_0)-g_\mathrm{d}(k,j_{r^\star}) \le \Delta$}
     \STATE serve $k$ from sector $j_{r^\star}$ of RIS $r^\star$
  \ELSE
     \STATE serve $k$ from $j_0$
  \ENDIF
\ENDFOR
\STATE set every RIS to its best state (ON); $\bar R(k)\leftarrow \bar R_0$
\STATE \textit{// per-slot loop}
\FOR{each slot $t$}
  \STATE refresh the estimated channel every $T_\mathrm{ref}$ (stale CSI)
  \FORALL{RIS $r$ whose decision time is due}
     \STATE $V_r(s)\leftarrow \sum_k \max(0,\,r_\mathrm{R}(k,s)-r_\mathrm{d}(k))/\bar R(k)$,\; $s\in\mathcal{A}_r$
     \STATE $s^\star \leftarrow \arg\max_{s} V_r(s)$
     \IF{$s^\star = s_r$}
        \STATE hold; next decision at $t+T_\mathrm{hold}$
     \ELSE
        \STATE OFF for $T_\mathrm{sw}$, set $s_r\leftarrow s^\star$, hold $T_\mathrm{hold}$; count a switch
     \ENDIF
  \ENDFOR
  \FORALL{sector $j$, PRB $n$}
     \STATE pick the type in \{V, H\,via\,RIS, rank-2, rank-2$+$RIS\} maximising $r(\mathrm{SINR})/\bar R(k)$
  \ENDFOR
  \STATE deliver rates (current channel and beams); $\bar R(k)\leftarrow (1-\tfrac{1}{T_c})\bar R(k)+r(k)/T_c$
\ENDFOR
\ENSURE per-user throughput, switches per RIS, ON share
\end{algorithmic}
\end{algorithm}

Inside each slot the surface and the scheduler act together, as in the second half of Algorithm~\ref{alg:ris}. A RIS does not pick its state for a single user. Among its allowed states it chooses the one that maximises a proportional-fair score: the sum over its candidate users of the extra rate the RIS brings over their direct link, each weighted by the inverse of that user's running average throughput. An allowed state is one whose beam exists, points below the horizon, and falls inside the sector that feeds the RIS. A state change is not free: the RIS re-steers only at its own decision instants, it is off while the metal is pumped for the switching time $T_\mathrm{sw}$, and it then holds the new state for at least $T_\mathrm{hold}=\max(10\,\text{ms},5T_\mathrm{sw})$. A RIS therefore cannot chase the fast fading and switches at most a few times per second. The proportional-fair scheduler then gives each physical resource block to the transmission that maximises the fair rate, choosing between the direct beam, the beam through the RIS, and a rank-2 combination of the two, and it updates the running averages. All these decisions use channel knowledge that is up to one CSI period (5\,ms) old, as in a real system.

Every case is run with the same user drops, shadowing and fading as the reference without RIS (common random numbers), so the gain of each user is measured against the same user without RIS.

%==================================================================================================
\section{System-Level Results}
\label{sec:results}
All results concern the users inside the coverage holes (hole users). Every case is simulated with the same user drops, shadowing and small-scale fading as the reference without RIS (common random numbers), so that the gain of each user is measured against the same user without RIS (paired gain). Intervals are 95\,\% bootstrap intervals over the hole users (2000 resamples, the same users for the case and for the reference). The headline cases use eight drops; the comparisons of Sections~\ref{sec:res_fields}--\ref{sec:res_energy} that vary one model or control parameter use two drops, which does not change the ranking of the cases. The cases are listed in Table~\ref{tab:cases}.

\begin{table}[t]
\caption{Cases of the system-level study. All liquid-metal (LM) cases use the same $32\times32$ surface at the same position.}
\label{tab:cases}
\centering
\footnotesize\setlength{\tabcolsep}{3pt}
\begin{tabular}{@{}lp{48mm}@{}}
\toprule
Case & Description \\
\midrule
No RIS & reference \\
LM-RIS, liquid at rest & every element in the same liquid position, state (0,\,0) \\
LM-RIS, column control & one liquid position per column (azimuth steering only) \\
LM-RIS, 2-D, 5\textdegree & per-element liquid positions, 5\textdegree{} library \\
LM-RIS, 2-D, 2.5\textdegree & per-element liquid positions, 2.5\textdegree{} library \\
LM-RIS, full-wave & CST fields at the deployment incidence, used as computed \\
Ideal RIS & continuous phase, same size and steering grid (also 3-bit) \\
\bottomrule
\end{tabular}
\end{table}

%--------------------------------------------------------------------------------------------------
\subsection{From Full-Wave Fields to 3GPP Links}
\label{sec:res_fields}
Every RIS link of the simulator is computed from the bistatic far field of the $32\times32$ liquid-metal surface obtained in CST (Section~\ref{sec:fields2sls}); no element is idealised. Section~\ref{sec:fullwave} showed that these fields follow the generalised law of reflection (pointing error: median 0.32\textdegree, maximum 0.92\textdegree, over 104 steering states at the deployment incidence) and that the CST-calibrated model reproduces the full-wave beam peak (median difference 0.00\,dB). This subsection asks two questions at network level: how strong is the path through the RIS compared with the direct path, and does the fidelity of the fields change the throughput.

\Figure[t!](topskip=0pt, botskip=0pt, midskip=0pt)[width=\textwidth]{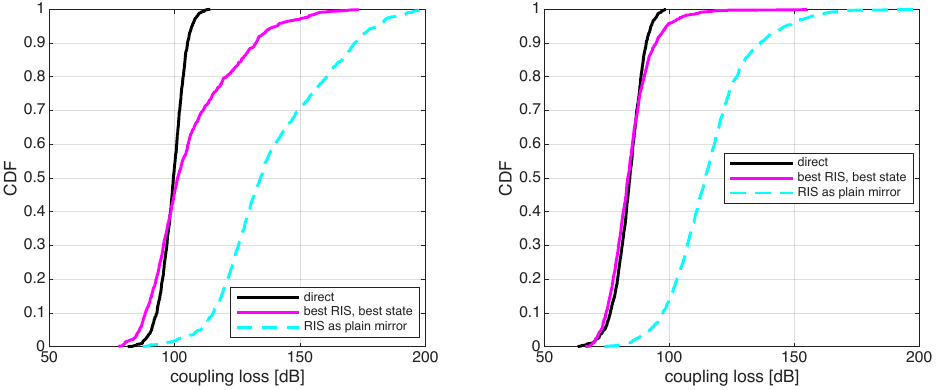}
{\textbf{Coupling loss of the hole users, UMa (left) and UMi (right).} Direct: best sector. Best RIS: cascaded BS--RIS--user path through the best RIS in its best allowed liquid configuration. Liquid at rest: the same RIS with every element in state (0,\,0). Users without a usable RIS path are off the plot. Eight drops.\label{fig:linkbudget}}

\subsubsection{Link budget}
Fig.~\ref{fig:linkbudget} compares three coupling losses for each hole user: the direct link from the best sector, the cascaded path through the best RIS with the liquid in the best allowed configuration, and the same RIS with the liquid at rest. A RIS path is usable---the user is in front of the surface, with line of sight on both the base-station--RIS and the RIS--user hop---for 1036 of the 1194 hole users in UMa (87\,\%) and for 1269 of the 1280 hole users in UMi (99\,\%). The median coupling loss through the RIS is 101.2\,dB in UMa and 83.3\,dB in UMi, against 99.5\,dB and 84.2\,dB for the direct link. The RIS therefore does not replace the base station: it adds a second path of comparable strength, which the scheduler can use alone or together with the direct path (rank-2 transmission with one layer through the RIS).

The liquid position decides whether this second path exists. With the liquid at rest the median coupling loss through the same RIS is 134.2\,dB (UMa) and 114.3\,dB (UMi); moving the liquid into the steered configuration lowers it by a median of 32.8\,dB and 31.0\,dB for the same user. The RIS is oriented so that its specular reflection points at the centre of the hole, but the $32\times32$ aperture forms a beam of about 3\textdegree{} at 8.3\,GHz, whereas the hole, seen from the RIS, spans about $\pm$35--40\textdegree: at rest the surface serves only the few users near the centre, and the liquid must move to reach the others.

Fig.~\ref{fig:sinr} plots the large-scale SINR of the hole users on the direct link and through the best candidate RIS. The two distributions are comparable, and over part of the weak tail the RIS path alone is not stronger than the direct link. The gain reported below therefore does not come from the RIS beating the direct link everywhere, but from the scheduler keeping, for each user, the better of the two paths and, where both are strong, adding the second (RIS) stream through rank-2 transmission.

\Figure[t!](topskip=0pt, botskip=0pt, midskip=0pt)[width=\textwidth]{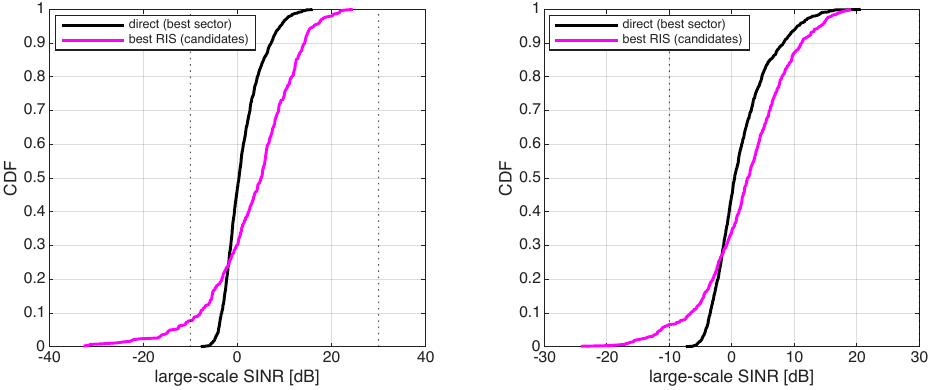}
{\textbf{Large-scale SINR of the hole users, UMa (left) and UMi (right).} Direct: best serving sector. Best RIS: strongest candidate RIS in its best allowed state. Eight drops.\label{fig:sinr}}

\Figure[t!](topskip=0pt, botskip=0pt, midskip=0pt)[width=\textwidth]{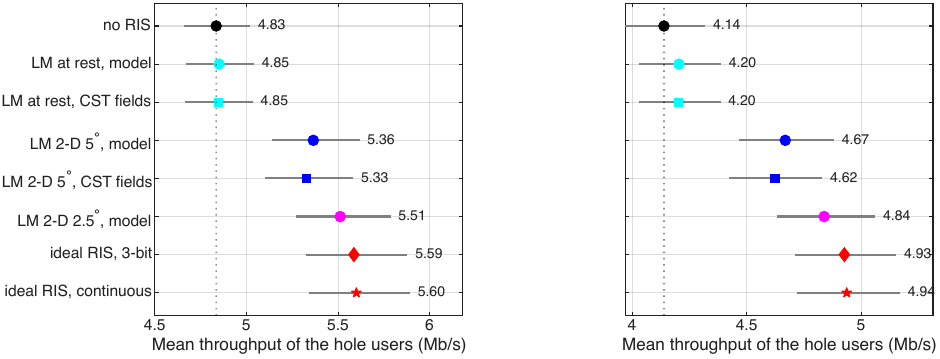}
{\textbf{Throughput of the hole users with the RIS described by the full-wave fields as computed, by the CST-calibrated model and by an ideal RIS, UMa (left) and UMi (right).} Liquid at rest is shown for the full-wave fields and for the model. Two drops.\label{fig:fidelity}}

\subsubsection{Does the fidelity of the fields matter?}
Fig.~\ref{fig:fidelity} repeats the system-level simulation with three descriptions of the same RIS. In the full-wave case the 104 far fields computed by CST at the deployment incidence are used as they are, in the physical frame of the panel; in the model case the CST-calibrated library on the 5\textdegree{} grid is used (153 states); the ideal RIS has continuous phase, the same size and the same 2.5\textdegree{} steering grid.

The full-wave fields and the model give the same mean throughput of the hole users within 1.1\,\%: 5.33 vs 5.36\,Mb/s in UMa and 4.62 vs 4.67\,Mb/s in UMi. With the liquid at rest the two descriptions coincide (4.85 and 4.20\,Mb/s in both). The specular leakage and the side-lobe errors of the model, visible at field level in Section~\ref{sec:fullwave}, therefore shift the network result by about one percent, and a CST-calibrated array-factor model is sufficient for system-level studies of this surface. When the calibrated model is restricted to the same 104 states as the full-wave fields, it gives 5.28 and 4.64\,Mb/s, within one percent of the raw fields (0.9\,\% lower in UMa, 0.3\,\% higher in UMi); the small remaining gap to the 153-state model (a further 1.7\,\% in UMa and 0.7\,\% in UMi) is the larger steering grid, not the element model. The 104 states are those of the 5\textdegree{} grid whose beams stay within 70\textdegree{} of the normal at the deployment incidence.

The ideal RIS gives 5.60\,Mb/s in UMa and 4.94\,Mb/s in UMi. The liquid-metal RIS on the same 2.5\textdegree{} grid reaches 98.4\,\% and 98.0\,\% of it (5.51 and 4.84\,Mb/s), and a 3-bit ideal RIS gives practically the same as the continuous one (5.59 and 4.93\,Mb/s). These figures compare absolute throughput; measured on the stricter quantity, the extra throughput a RIS adds over the no-RIS reference, the liquid-metal surface still recovers 88.3\,\% (UMa) and 87.5\,\% (UMi) of what the ideal RIS adds. Eight liquid positions per element, with their real amplitude and phase, are thus not a limitation at network level: the gains reported in the rest of this section are a property of the liquid-metal surface, not of an idealised element model.

%--------------------------------------------------------------------------------------------------
\subsection{Moving the Liquid: At Rest, per Column, per Element}
\label{sec:res_liquid}

Fig.~\ref{fig:cdf} shows the impact of liquid-metal reconfiguration. It plots the throughput of the hole users for five cases, and, on the right, the paired gain of each user against the same user without a RIS. The cases follow a clear order in both scenarios: no RIS, the liquid at rest, column control, two-dimensional control on a 5\textdegree{} grid, and two-dimensional control on a 2.5\textdegree{} grid. Each step moves the curve to the right, so finer control gives more throughput.

With the liquid at rest the surface is only a plain mirror, and it barely helps: the mean throughput of the hole users rises by 0.4\,\% in UMa and 0.9\,\% in UMi over the no-RIS reference (5.12 and 4.22\,Mb/s). Column control, which can steer only in azimuth, adds 6.6\,\% and 8.8\,\%. Two-dimensional control, which steers in both azimuth and elevation, adds 12.1\,\% and 15.4\,\% on the 5\textdegree{} grid and 15.0\,\% and 20.1\,\% on the 2.5\textdegree{} grid. The mean reaches 5.89\,Mb/s (95\,\% interval [5.76, 6.03]) in UMa and 5.07\,Mb/s ([4.94, 5.20]) in UMi. Column control recovers only about 44\,\% of the two-dimensional gain in both scenarios, which is the clearest sign that steering in elevation is what matters for these users.

\begin{table}[t]
\caption{Mean throughput of the hole users, eight drops. Gain is against the same users without a RIS (bounded 3\,dB policy).}
\label{tab:liquid_kpi}
\centering
\begin{tabular}{lcc}
\hline
Case & UMa gain & UMi gain \\
\hline
No RIS (5.12 / 4.22\,Mb/s) & reference & reference \\
Liquid at rest (plain mirror) & $+0.4\,\%$ & $+0.9\,\%$ \\
Column control (azimuth only) & $+6.6\,\%$ & $+8.8\,\%$ \\
Two-dimensional, 5\textdegree{} grid & $+12.1\,\%$ & $+15.4\,\%$ \\
Two-dimensional, 2.5\textdegree{} grid & $+15.0\,\%$ & $+20.1\,\%$ \\
\hline
\end{tabular}
\end{table}

The gain is not spread evenly. With the bounded policy about one hole user in three gains more than 10\,\% (35\,\% in UMa, 38\,\% in UMi), while the median user gains little, because many hole users have no usable path to a RIS at all. For the users the RIS does reach, the effect is on the weak tail: the 5th-percentile throughput rises from 2.67 to 2.87\,Mb/s in UMa and from 1.78 to 2.00\,Mb/s in UMi. Read as an outage probability $P_\mathrm{out}(R_\mathrm{th})=\Pr(R_\mathrm{UE}<R_\mathrm{th})$, the same curves (Fig.~\ref{fig:cdf}) give the share of hole users below a target rate, and two-dimensional control lowers this outage at every threshold: the share below 5\,Mb/s falls from 51.8\,\% without a RIS to 39.7\,\% in UMa and from 70.3\,\% to 56.3\,\% in UMi, and the share below 3\,Mb/s from 8.0 to 5.9\,\% and from 26.6 to 17.8\,\%. This is the behaviour we want from a coverage-hole tool, and we never claim a benefit for users who already have a good direct link.

\Figure[t!](topskip=0pt, botskip=0pt, midskip=0pt)[width=0.9\textwidth]{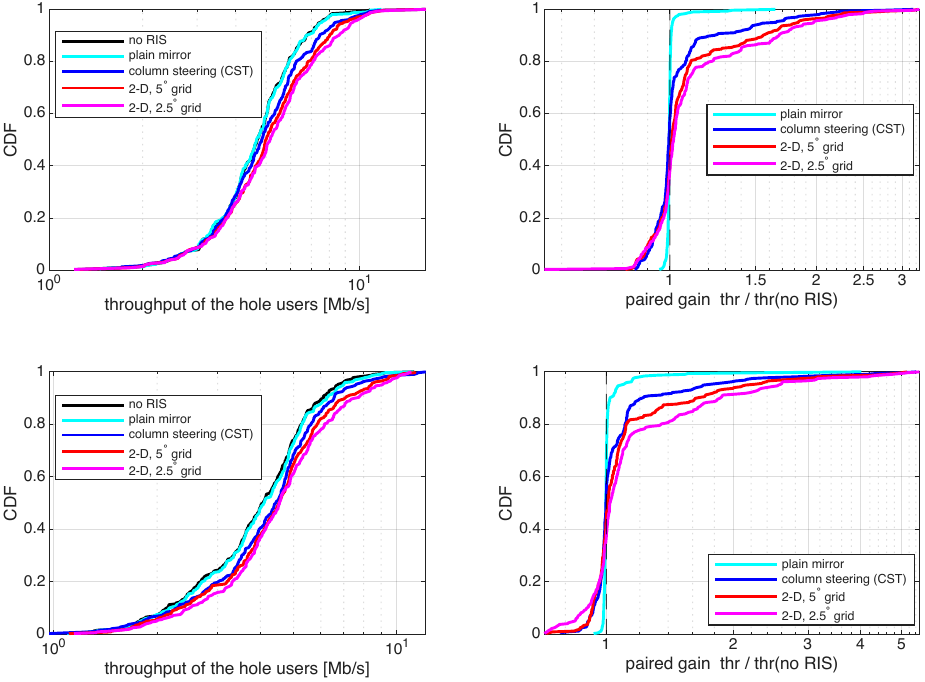}
{\textbf{Throughput of the hole users (left) and paired gain of the same user with vs without RIS (right), UMa (top) and UMi (bottom).} Eight drops.\label{fig:cdf}}

\subsection{How Fast Must the Liquid Move?}
\label{sec:res_tsw}
A liquid-metal RIS re-steers by pumping the metal, which takes a switching time $T_\mathrm{sw}$ much longer than the nanoseconds of a PIN diode. Fig.~\ref{fig:tradeoff} asks how much this slowness costs. It sweeps $T_\mathrm{sw}$ from 10\,ms to 1\,s for the two attachment policies and reports the mean and 5th-percentile throughput of the hole users, the share of users moved to a neighbour sector, the number of state changes per RIS and second, and the share of time a RIS is active.

The bounded attachment policy shows low sensitivity to $T_\mathrm{sw}$. A user attaches to a RIS only when the direct link of that RIS's sector is within 3\,dB of the user's best direct link (the bounded rule of Algorithm~\ref{alg:ris}), so few users share each RIS and the RIS rarely needs to change state. The mean throughput moves little as $T_\mathrm{sw}$ grows (from 5.51 to 5.43\,Mb/s in UMa and from 4.84 to 4.76\,Mb/s in UMi), the weak tail stays steady, and each RIS changes state fewer than twice per second even at the fastest setting. This policy works with any liquid-metal RIS, however slowly it pumps.

The aggressive (unbounded) policy tells a different story. By letting a user attach to the best RIS anywhere, even across sector borders, it reaches a higher mean when the liquid is fast (5.85\,Mb/s in UMa and 5.37\,Mb/s in UMi at $T_\mathrm{sw}=10$\,ms), because now many users share each RIS and the surface must keep re-steering between them, at about 4 to 6 state changes per RIS and second. As $T_\mathrm{sw}$ grows the RIS can no longer follow, and the additional users experience severe throughput degradation: the mean falls back towards the bounded value, and the weak tail is hit hardest. At $T_\mathrm{sw}=200$\,ms the 5th-percentile throughput in UMa drops below the no-RIS reference (2.44 against 2.58\,Mb/s), and in the limit where the state is set once per drop and never re-steered it halves in UMi (0.87 against 1.78\,Mb/s). The message is simple: fast liquid is not needed to use a RIS safely, but it is what makes the aggressive, cross-sector policy pay off instead of hurting the very users it is meant to help.

\Figure[t!](topskip=0pt, botskip=0pt, midskip=0pt)[width=\textwidth]{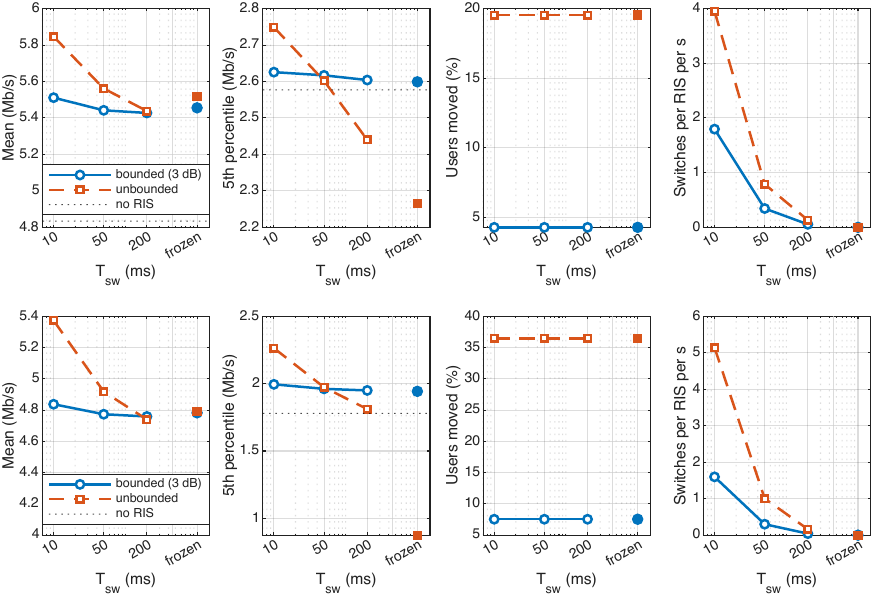}
{\textbf{Attachment policy and liquid-metal switching time.} Mean and 5th-percentile throughput of the hole users, share of users moved to a neighbour sector, switches per RIS and second, and ON share, for bounded (3\,dB) and unbounded RIS-aware attachment. Two drops.\label{fig:tradeoff}}

\subsection{Holding the Beam at Zero Power}
\label{sec:res_energy}

A liquid-metal RIS keeps its beam with no holding power at all: once the metal is pumped into place, it stays there, and holding a state costs nothing (we account only for the RIS layer, not the base stations). A PIN-diode or varactor RIS cannot do this, because every element must be biased all the time just to keep the same beam. For the RIS layer of the seven inner sites this holding power is large: about 10.2\,W per RIS for PIN diodes and 0.93\,W per RIS for varactors, spent continuously whether or not the beam ever changes. The liquid-metal surface spends energy only when it moves, and in our runs it rarely moves: about 85\,\% of the RIS never change state in two seconds, and with the safe policy a RIS changes state fewer than twice per second.

Fig.~\ref{fig:energy} turns this into an efficiency, the number of extra bits the RIS layer delivers for each joule of power it draws, and plots it against the energy $E_\mathrm{sw}$ of a single state change. The horizontal lines are the PIN-diode and varactor surfaces holding the same beams; their efficiency is fixed, because their power is spent on holding, not on steering. The liquid-metal curve falls as $E_\mathrm{sw}$ grows, since a surface that moves more often pays more, but over a wide range of $E_\mathrm{sw}$ it stays above both lines. With the safe policy the liquid-metal RIS matches the varactor only when one state change costs about 0.5\,J at the fastest switching and about 16\,J at the slowest; it matches the higher-power PIN surface only at 6.2\,J and 190\,J. In other words, as long as a pump stroke costs less than roughly half a joule the liquid-metal surface is more energy-efficient than a varactor RIS holding the same beams, and far more efficient than a PIN one.

We do not measure the switching energy here. We model the liquid-metal RIS power as $P_\mathrm{LM}=P_\mathrm{idle}+f_\mathrm{sw}E_\mathrm{sw}$, where $P_\mathrm{idle}$ is the standby draw of the controller, valves and pump electronics, $f_\mathrm{sw}$ the switch rate measured in the network, and $E_\mathrm{sw}=P_\mathrm{act}T_\mathrm{sw}$ the energy of one whole-surface state change (markers at $P_\mathrm{act}=1$ and 5\,W). For $f_\mathrm{sw}=1.6$\,s$^{-1}$ and $E_\mathrm{sw}=0.1$\,J, $P_\mathrm{LM}$ is 0.16, 0.26 and 0.66\,W for a standby of 0, 0.1 and 0.5\,W, below the 0.93\,W of a varactor surface; a higher standby of 1\,W gives 1.16\,W, just above the varactor but still far below the 10.2\,W of a PIN one. The PIN and varactor figures are the per-element bias-network powers reported in the literature; a biased element does not necessarily draw this power continuously, so we treat them as an upper bound. The comparison is thus a guide to where the near-zero holding power of the liquid metal pays off, not a measured energy budget.

\Figure[t!](topskip=0pt, botskip=0pt, midskip=0pt)[width=\textwidth]{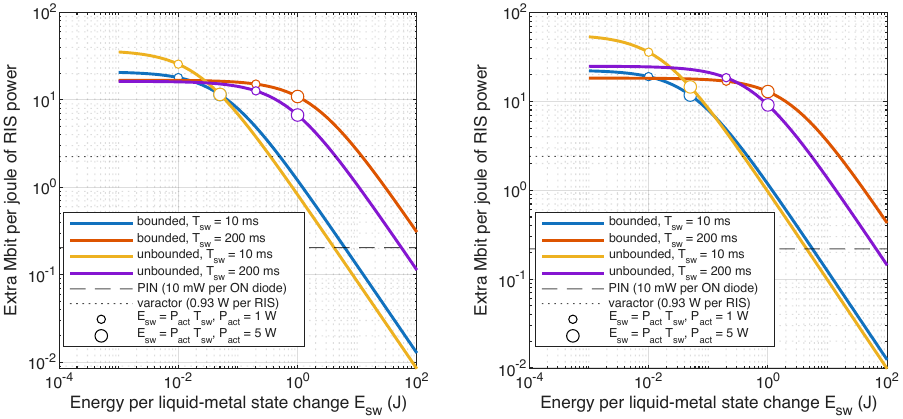}
{\textbf{Energy efficiency of the RIS layer of the seven inner sites, UMa (left) and UMi (right)}: extra Mbit delivered per joule of RIS power versus the energy of one liquid-metal state change $E_\mathrm{sw}$. The four curves are the bounded and unbounded attachment policies at $T_\mathrm{sw}=10$ and 200\,ms. Horizontal lines: PIN-diode (10\,mW per ON diode) and varactor (0.93\,W per RIS) surfaces holding the same beams; their power is spent on holding, so it does not depend on $E_\mathrm{sw}$. Markers: $E_\mathrm{sw}=P_\mathrm{act}T_\mathrm{sw}$ with $P_\mathrm{act}=1$ and 5\,W (assumption). Two drops.\label{fig:energy}}

\subsection{Robustness}
\label{sec:res_robust}
The headline numbers are averages over many random user drops, so we check that they do not depend on the choices behind the simulation. First, the number of drops: the headline uses eight drops with 95\,\% bootstrap intervals, and two drops already give almost the same result, only a little lower (the two-dimensional gain is $+14\,\%$ instead of $+15\,\%$ in UMa and $+17\,\%$ instead of $+20\,\%$ in UMi), with the same ranking of the cases. The results have therefore converged.

Second, the RIS path in our model has no small-scale fading, which could make it look too steady. We add Ricean fading on the RIS-to-user hop, with a strong line-of-sight factor of 9\,dB, and the mean throughput of the hole users barely moves: 5.50 against 5.51\,Mb/s in UMa and 4.82 against 4.84\,Mb/s in UMi, a change below half a percent. Third, the bandwidth: widening the carrier from 20 to 100\,MHz scales every absolute rate by about five, as expected for an interference-limited network, but leaves the relative gains almost unchanged ($+13.5\,\%$ against $+14.1\,\%$ in UMa, $+16.5\,\%$ against $+16.9\,\%$ in UMi). The gain we report is a property of the surface and the geometry, not of the bandwidth.

Fourth, the users outside the holes. With the bounded policy the RIS takes nothing from users who already have a good direct link: their mean throughput is unchanged (10.27 against 10.21\,Mb/s in UMa, 10.47 against 10.45\,Mb/s in UMi). With the aggressive policy it even rises a little ($+3\,\%$ in UMa, $+6.6\,\%$ in UMi), because users moved onto a RIS free base-station resources for the rest. Finally, the rates are computed with a 5\,ms delay on the channel state, which makes the scheduler slightly optimistic, but the bias is the same for the direct and the RIS streams, so the comparison between the cases, which is what the paper reports, is not distorted.

%==================================================================================================
\section{Limitations}
\label{sec:limits}

This study has clear limits. We work at a single frequency, 8.3\,GHz, and with a single surface size, $32\times32$ elements. The unit cell is narrowband: its eight states keep a usable phase spread only over about 0.3\,GHz around the design frequency, so the broadband behaviour and the use of larger surfaces, such as $64\times64$, are left for future work. We also use one surface orientation and a single incidence angle for every RIS, with a mirrored cell for the second RIS of a sector; this is a design choice that keeps the full-wave library small, and it costs little because the incidence angle changes by less than half a degree across the deployment, but a full study would let the incidence vary from RIS to RIS.

The switching time and the switching energy of the liquid metal are not measured here. We treat the switching time as a parameter and sweep it, and we take the switching energy as the pump power times that time, so the energy comparison in Section~\ref{sec:res_energy} shows where the zero-hold property pays off rather than a measured budget. A $4\times4$ liquid-metal prototype is being built, and a direct measurement of the reflection phase, the switching time and the energy is the natural next step to close this gap.

Finally, the coverage hole is our own construct. The 3GPP stochastic model has enough macro diversity that a user is rarely cut off from every site, so we place the holes by hand, as 40\,m (UMa) or 20\,m (UMi) spots at the cell edge with no line of sight to any site, and we study only the users inside them. The size, the shape and the placement of these holes, together with the distance between a RIS and its hole, all affect how many users a RIS can reach; we fix them here and leave a sweep of these geometry parameters, and of the user load per sector, as future sensitivity work. None of these limits changes the main message, which is about the value of real full-wave fields and of steering in both azimuth and elevation, but each marks where the numbers should not be read as general.

\section{Conclusion}
\label{sec:conclusion}
We have designed a liquid-metal reconfigurable intelligent surface for coverage holes and, for the first time, characterised it with full-wave electromagnetic fields at the real three-dimensional deployment incidence and then evaluated it inside a 3GPP system-level simulation of the urban-macro and urban-micro scenarios. Because the fields are those of the whole $32\times32$ surface, they already contain the mutual coupling between elements and the finite size of the array, so the network results rest on the real behaviour of the surface and not on an idealised element model. A check against theory and against a calibrated array-factor model supports this: the steered beams follow the generalised law of reflection within a third of a degree, and the system-level results computed from the raw fields and from the calibrated model agree to about one percent.

The main lessons are simple. Steering in both azimuth and elevation is what helps the users in a coverage hole: per-element two-dimensional control raises their mean throughput by about 15\,\% in urban-macro and 20\,\% in urban-micro, while column control, which steers only in azimuth, recovers less than half of this. The liquid-metal surface reaches about 98\,\% of an ideal continuous-phase RIS of the same size in absolute throughput, and recovers about 88\,\% of the gain a RIS adds; this small gap is set by the eight liquid states and their phase quantisation, not by the mechanical switching, which costs almost nothing at the network level. Its two physical features map directly onto network choices: the surface holds its beam at zero holding power, which makes it more energy-efficient than biased PIN or varactor surfaces whenever a state change is cheap, and its switching time sets how aggressively a user may be attached to a RIS in a neighbouring sector, since only fast liquid keeps that aggressive policy from hurting the weakest users. We report these gains only for users in coverage holes, and never for users who already have a good direct link. Measuring the switching time and energy of a liquid-metal prototype, and extending the surface to wider bands and larger sizes, are the natural next steps.
\bibliographystyle{IEEEtran}
\bibliography{paper1}
\begin{IEEEbiography}[{\includegraphics[width=1in,height=1.25in,clip,keepaspectratio]{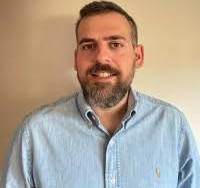}}]{SPYROS LAVDAS(MEMBER, IEEE)}
received the degree in electrical and computer engineering from the Democritus University of Thrace, Greece, and the Ph.D. degree in electronic and electrical engineering from University College London (UCL), U.K. He is an Assistant Professor with the Department of Computing and Mathematics, Deree -- The American College of Greece (ACG), Athens, Greece, and a member of the SWiFT Lab of the ACG Research Center. His research interests include wireless communications, liquid antennas, reconfigurable antennas and intelligent surfaces, beamforming and MIMO, 5G/6G and mmWave systems, RF and microwave design, computational electromagnetics, the Internet of Things and LoRaWAN, and physical layer security, with machine learning as a common tool.
\end{IEEEbiography}

\begin{IEEEbiography}[{\includegraphics[width=1in,height=1.25in,clip,keepaspectratio]{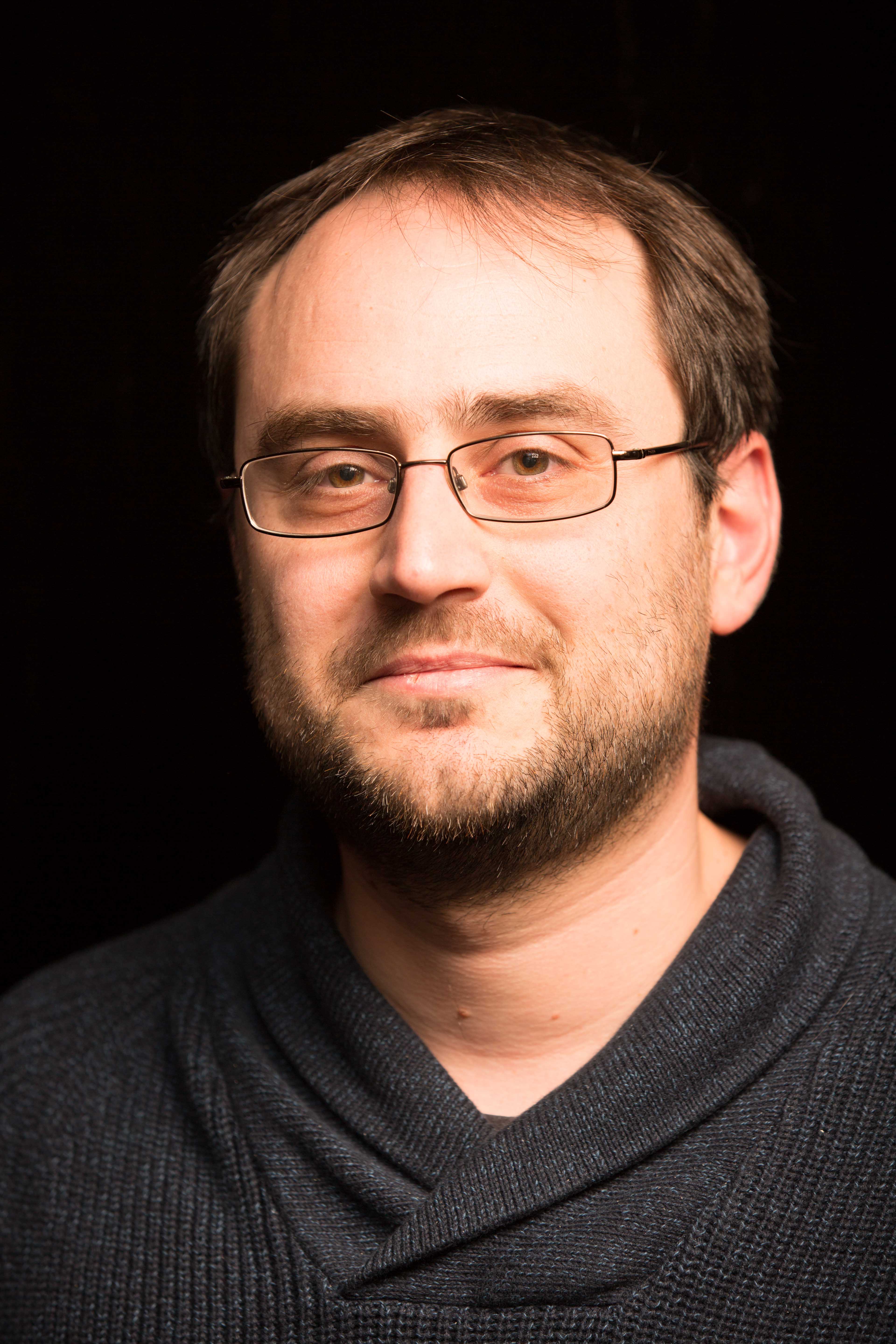}}]{GEORGE A. ROPOKIS}
received the Diploma degree in computer engineering and informatics from the University of Patras, Greece, in 2004, the M.Sc. degree in mobile and satellite communications from the University of Surrey, U.K., and the Ph.D. degree in wireless communications from the University of Patras, in 2010. From 2012 to 2014, he was a Visiting Scientist with the Mobile Communications Department, EURECOM, France. From 2016 to 2018, he was a Research Fellow with the CONNECT Centre, Trinity College Dublin, Ireland. From 2018 to 2022, he was an Associate Professor with CentraleSup\'elec, Campus Rennes, France. He is currently an Associate Professor with the Department of Computing and Mathematics, The American College of Greece, Athens, Greece. His research interests include the performance analysis and optimization of wireless communication systems.
\end{IEEEbiography}

\begin{IEEEbiography}[{\includegraphics[width=1in,height=1.25in,clip,keepaspectratio]{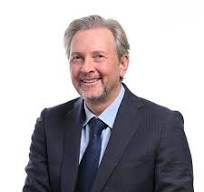}}]{CONSTANTINOS B. PAPADIAS (Fellow, IEEE)}
is the Associate Vice President for Research and Innovation of The American College of Greece (ACG), where he is also the Executive Director of the Research, Technology and Innovation Network (RTIN), Head of the Smart Wireless Future Technologies (SWiFT) Lab, and Professor of Information Technology. He recently served as interim Dean of Deree College's School of Science and Technology and, before that, was the Dean of Athens Information Technology (AIT). He was an Adjunct Professor with Columbia University, Carnegie Mellon University, Aalborg University, and the University of Cyprus. He has been active in signal processing, machine learning, wireless systems and networks, and biomedical engineering for over 30 years, with over 260 papers, 12 patents, 4 books, more than 11\,800 citations (h-index 52), and 4 best paper awards. He has participated in several EU-funded projects, including the ongoing SNS-6G project MULTIPLY-6G and the MSCA Doctoral Network ISLANDS, where he is Scientific Manager. He is a Fellow of IEEE, the European Alliance of Innovation, and the International Artificial Intelligence Industry Alliance. He was a member of Greece's sectorial scientific council of Engineering Sciences (2020--2022) and recently served as the IEEE Signal Processing Society's Director-at-Large for Region 8.
\end{IEEEbiography}
\EOD
\end{document}